\documentclass[aps,prb,twocolumn,showpacs,preprintnumbers,amsmath,amssymb]{revtex4-2}

\usepackage[utf8]{inputenc}
\usepackage{appendix}
\usepackage{graphicx}
\graphicspath{{Figures/}}
\usepackage{hyperref}
\usepackage{cancel}
\usepackage{units}
\usepackage{amsmath,amssymb}
\usepackage{multirow}
\usepackage{rotating}
\usepackage{soul}
\usepackage{color}
\usepackage{newtxmath}

\begin{document}
\title{Quasi-one-dimensional adsorbate-induced refaceting and plasmon evolution mediated by gold atomic wires on Si(775)}
\author{Zamin Mamiyev$^{1}$}\email{zamin.mamiyev@physik.tu-chemnitz.de}
\author{and Herbert Pfn\"ur$^{2}$}
\address{$^1$Institut f\"ur Physik, Technische Universit\"at Chemnitz, Reichenhainer Str.~70, D-09126 Chemnitz, Germany}
\address{$^2$Institut f\"ur Festk\"orperphysik, Leibniz Universit\"at Hannover, Appelstr. 2, D-30167 Hannover, Germany}
%
%
%
\begin{abstract}
Strongly bound adsorbates reshape crystal surfaces by changing facet free energies. Keeping the average surface orientation fixed, we show that increasing amounts of Au at submonolayer concentrations drive a sequence of refaceting transitions on vicinal Si(775). 
The quasi-one-dimensional (quasi-1D) nature of Au atomic wires stabilizes the sequence of (775), (332),  (553), and (331)-oriented facets as a function of Au concentration, as seen with highly resolved low-energy electron diffraction. 
The macroscopic surface orientation is maintained by coexistence of these with (111) facets at Au coverages above 0.40 monolayer (ML), as evident from the appearance of the $\sqrt{3}\times\sqrt{3}$ diffraction pattern characteristic of 1~ML of Au on Si(111).
Thus, quasi-1D properties are mixed with anisotropic 2D properties.   
Plasmon dispersion was investigated with momentum-resolved high-resolution electron energy-loss spectroscopy.
This dispersion turns out to be strictly anisotropic and allows further identification of the various facets. 
The absence of any plasmon signal from (111) terraces suggests that these terraces are insulating. 
The dominant mechanism for plasmon decay is electron-hole pair generation, which is also sensitive to disorder. It provides further evidence for the strong correlation between structural and electronic properties of stepped Si under submonolayer Au adsorption.  
\end{abstract}
\pacs{}
\keywords{atomic chains, superstructure, nanowires, Si surface, quasi-1D}
\maketitle
%
%
\section{Introduction}
The equilibrium shape of a small crystal follows from the Wulff construction, which minimizes the total surface free energy at fixed volume \cite{Wulff1901,Herring1951}. 
Macroscopic crystals do not reach this shape; a surface of fixed macroscopic orientation can only decompose into facets that on average preserve this orientation \cite{Williams1991}. 
Since the total number of steps is also fixed, only the relative stability of surface orientations matters. 
Adsorbates change this stability: they lower the surface free energy through adsorption at sites whose density and binding energy depend on the crystal orientation. 
Thus, orientations that are unstable or metastable on the clean surface can become stable. 
The result is spontaneous refaceting, which depends on the atomic density, the structure, and the binding energy of the adsorbate layer \cite{Chen2003}.

Vicinal Si(111) is a particularly rich example of such behavior. The clean surface already forms (111)-7$\times$7 terraces separated by step bunches or steep facets. Adsorption of submonolayers of Au reorients these facets, whose orientation changes with coverage \cite{Hild2002,Pedri2007,Pedri2007a}. Specific examples are the vicinal Si(hhk) surfaces (h = k+2, k integer), on which anisotropic atomic chains are formed spontaneously by Au adsorption, and the facet orientation sets the chain spacing and thus the electronic properties of the wire array.

\par The atomic wires on semiconductor surfaces are of general interest, since they provide model systems for investigating the interplay between reduced dimensionality, atomic structure, and electronic properties.\cite{Snijders2010,Choi2019} 
They combine tunable quasi-one-dimensional (quasi-1D) electronic confinement with spin-orbit interaction, charge density waves, and metal-insulator transitions,\cite{Gruner1994,Hotzel2015a} host topological and correlated states.\cite{Im2026,Jalochowski2024,Kwapi2025} 
Moreover, they hold promise for atomic-scale interconnects in silicon-compatible electronics and THz energy transport.\cite{Pitters2024,Nagao2010review}

\par The atomic wires on Si(hhk) surfaces are structurally well-characterized \cite{Erwin2010,Himpsel2004}. The wire density can be tuned by the step density, i.e., by the macroscopic inclination, while the structural elements remain the same; the electronic structure, however, responds sensitively to local atomic rearrangements.\cite{Leroy2007,Ortega2007,Lichtenstein2018c,Chen2021,Sanna2018} 
Furthermore, sensitivity to small changes in Au concentration ($\thetaup_{\mathrm{Au}}$) was demonstrated, leading to structural instabilities with significant electronic modifications.\cite{Mamiyev2020b} 
While Si(553)-Au has been studied intensively,\cite{Song2015,Sanna2018,Chudzinski2021} Si(775)-Au, with its wider terraces, is far less explored. Electron diffraction and scanning tunneling microscopy (STM) studies on vicinal Si(111) surfaces tilted towards $[11\overline{2}]$ by angles between $3.8^{\circ}$ and $8^{\circ}$ identified the (775)-Au facet (terrace width 21.3~\AA) as robust at small $\thetaup_{\mathrm{Au}}$.\cite{Hild2002,Pedri2007,Pedri2007a} 
Double Au chains are formed on this facet at an optimal density of 0.32 monolayer (ML) of Au.\cite{Braun2017}
Contrary to earlier assumptions based on STM results \cite{Pedri2007}, these are located in the middle of the terraces. 
The electronic properties are characterized by charge transfer between Au, Si adatom and rest-atom chains \cite{Crain2004,Braun2017,Mamiyev2021b} that is also crucial for the stability of this configuration in case of deviations from the optimal $\thetaup_{\mathrm{Au}}$ for a given facet.\cite{Fink2022} The destabilization by Au coverage exceeding the optimal concentration for the array of wires on a given facet can already be qualitatively concluded from density functional theory (DFT) calculations \cite{Braun2017,Fink2022}. Although the surplus atoms can still be adsorbed with a small energy gain, the stability of the whole facet is lowered. 
While not observed here, it may even be feasible that the preset azimuthal orientation becomes unstable.  

\par Plasmons, the collective charge-density oscillations of the electron system, have proven highly sensitive to changes in these atomic wire arrays and in their local environment~\cite{Sanna2018, Mamiyev2021b,Tzschoppe2019}. Atomic wire plasmons are among the most fundamental manifestations of collective quantum behavior and provide a unique window into the interplay between electronic confinement, many-body interactions, and reduced dimensionality.\cite{Giamarchi2007,Tame2013} In one-dimensional (1D) wire arrays, the plasmon wavelength is far below that of light at the same energy, so that electromagnetic energy is confined at the nanoscale. 
Therefore, their dispersion is influenced by quantum confinement, interwire coupling, and the crossover from isolated channels to coupled electronic networks.\cite{Mamiyev2018,Tame2013,Nagao2010review,Mamiyev2018a} 
Because plasmons exist only on metallic facets and respond directly to terrace width, band filling, and interchain coupling, they are ideally suited to follow how adsorbate-driven refaceting reshapes the electronic properties of atomic wires.\cite{Sanna2018,Mamiyev2020}
The electronic properties of these facets and how the refaceting is reflected in the collective electronic response have not been addressed so far.

\par In this paper, we concentrate on the relative facet stabilities as a function of $\thetaup_{\mathrm{Au}}$ and the related electronic changes under the constraint of a fixed macroscopic surface orientation. For this purpose, we combine spot-profile-analysis low-energy electron diffraction (SPA-LEED) and, in order to identify plasmonic losses, electron energy-loss spectroscopy (EELS) to study Si(775)-Au over a broad range of $\thetaup_{\mathrm{Au}}$.
\begin{figure*}[ht]
\centering
\includegraphics[width=0.9\textwidth]{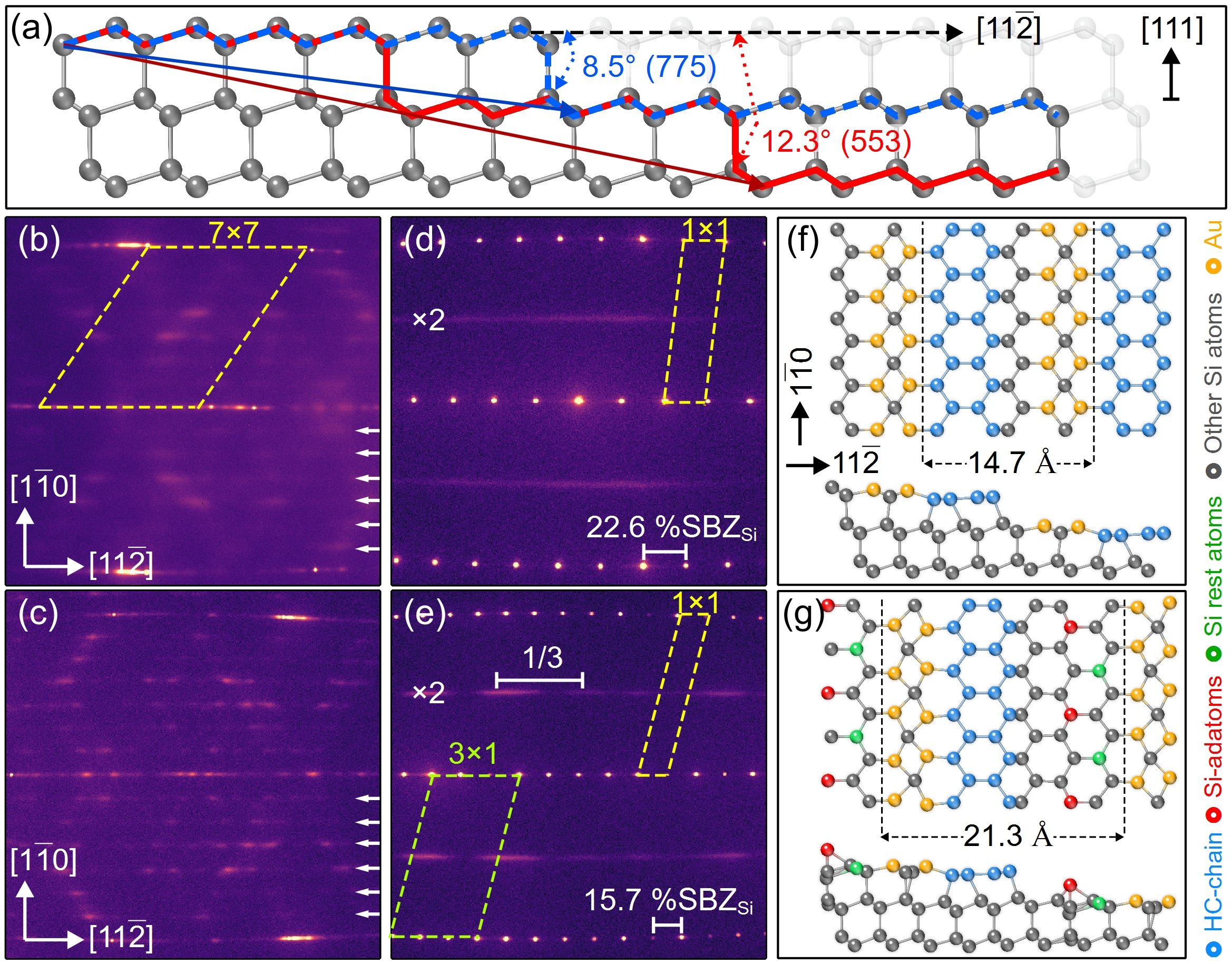}
\caption{(a) Ball model as a side view of Si(hhk) surfaces along the [1$\overline{1}$0] direction with (775) and (553) orientations. (b,c) SPA-LEED patterns for the pristine Si(553) and Si(775) surfaces, respectively. 
(d,e) The same surfaces after Au deposition of 0.48 ML on Si(553) and 0.32 ML on Si(775), respectively. 
The rhomboid in (b) marks the 7$\times$7 unit cell formed on the (111)-oriented mini-terraces. 
The rhomboids in (d,e) depict the 1$\times$1 unit cell of the periodic step arrays. The spot splittings are given in units of the Si surface Brillouin zone (SBZ). The 3$\times$1 in (e) emphasizes the 1/3 periodicity. All images were recorded at a primary energy of 138 eV. (f,g) Optimized structural models for the Si(553)-Au and Si(775)-Au, respectively, at the optimal Au concentrations \cite{Crain2004, Braun2017}. HC denotes the step-edge honeycomb chains. \label{fig1}}
\end{figure*}
\section{Experimental methods}
The experiments were performed in an ultra-high vacuum (UHV) chamber equipped with a  SPA-LEED \cite{Henzler1982} for structural analysis and a high-resolution electron energy loss spectrometer combined with a low-energy electron diffractometer (EELS-LEED) \cite{Claus1992} for plasmon measurements. The UHV setup operates at a base pressure of $5\times10^{-11}$ mbar.
For all measurements, small pieces ($15\times 8$ mm) cut from single-crystal Si(775) and Si(553) wafers ($\rho\approx{0.01}~{\Omega}$~cm) were first cleaned $\textit{ex situ}$ using sequential ultrasonic baths in acetone, petroleum benzene, and isopropanol to remove organic residues and surface contaminants from prior processing steps. They were then introduced into UHV and degassed at 600~$^\circ$C for 24 h. The sample surface was then cleaned by repeated rapid heating cycles to 1200~$^\circ$C in order to remove the oxide layer and to generate a long-range ordered reconstructed surface. 
Subsequently, the sample was slowly cooled to room temperature (RT) under ultra-high vacuum conditions, with the pressure maintained below $2\times10^{-10}$ mbar.

Before each surface preparation, the sample was rapidly annealed to 1200~$^\circ$C with resistive heating in the current direction parallel to the steps.
The corresponding gold amount was deposited from a gold pearl on a tungsten wire with a deposition rate of $\sim{0.1}$~ML/min while keeping the sample at 630~$^\circ$C. 
After deposition, the sample temperature was cooled down to RT, followed by a quick ($\sim$1~s) post-annealing step to 800 $^{\circ}$C.
Two quartz microbalances (QMBs) located directly on the evaporator and at the sample position, respectively, were used to precisely control the amount of adsorbed Au. 
Coverages are given with respect to the density of Si atoms in the (111) plane (1~ML = 7.84${\times}$10$^{14}$ atoms/cm$^{2}$) \cite{Sauerbrey1959}. 
Moreover, after each new preparation, a SPA-LEED image was taken to check the surface quality.

The plasmon measurements were performed using a home-built electron loss spectrometer combined with electrostatic deflection units providing both high momentum (0.001 \AA$^{-1}$) and energy ($\sim$25 meV) resolution.\cite{Nagao2000,Nagao2008} 
Since previous studies of the same systems have shown no significant dependence of the plasmon frequency on the primary electron energy, a single energy was used throughout the measurements.\cite{Sanna2018, Lichtenstein2018} 20 eV was selected to provide an optimum signal-to-noise ratio while maintaining a relatively low primary energy, thereby preserving surface sensitivity. 
In both EELS and SPA-LEED measurements, the probe beam covers a spot of approximately 1 mm diameter.
\section{Results and Discussion}
\subsection{Au-induced stabilization of (553) and (775) facets}
A schematic (cross-sectional) view of the (553) and (775) surfaces (without surface reconstruction) is shown in Fig.~\ref{fig1}(a). As seen in the  SPA-LEED images of these clean surfaces presented in Figs.~\ref{fig1}(b,c), all diffraction spots, including those originating from the regular step-step distances, appear elongated in the direction normal to the steps due to missing long-range order between step edges and, for the (7$\times$7) structure on the flat mini-terraces, a lack of correlation between different terraces. 
However, long-range order is strongly promoted by adsorption and annealing of appropriate amounts of Au on these surfaces.
Indeed, a regularly ordered step train is observed after deposition of 0.32 ML of Au on Si(775) and of 0.48 ML of Au on Si(553), as is obvious from the sharp and perfectly round spots marked as a $(1\times 1)$  unit cell in Figs.~\ref{fig1}(d,e). 
The spot separation along the [$11\overline{2}$] direction at the indicated optimum wire coverages (OCWs) corresponds to the expected regular step array with average terrace widths of 21.3~\AA\ and 14.7~\AA, respectively. 
In other words, long-range ordered step arrays characteristic of the (775) and (553) surfaces are observed only after the adsorption of 0.32 ML and 0.48 ML of Au, respectively. The top and side views of the structures formed with one double-chain of Au on each terrace \cite{Crain2004,Aulbach2013} are shown in Figs.~\ref{fig1}(f,g). 

\begin{figure*}[ht]
\includegraphics[width=0.9\textwidth]{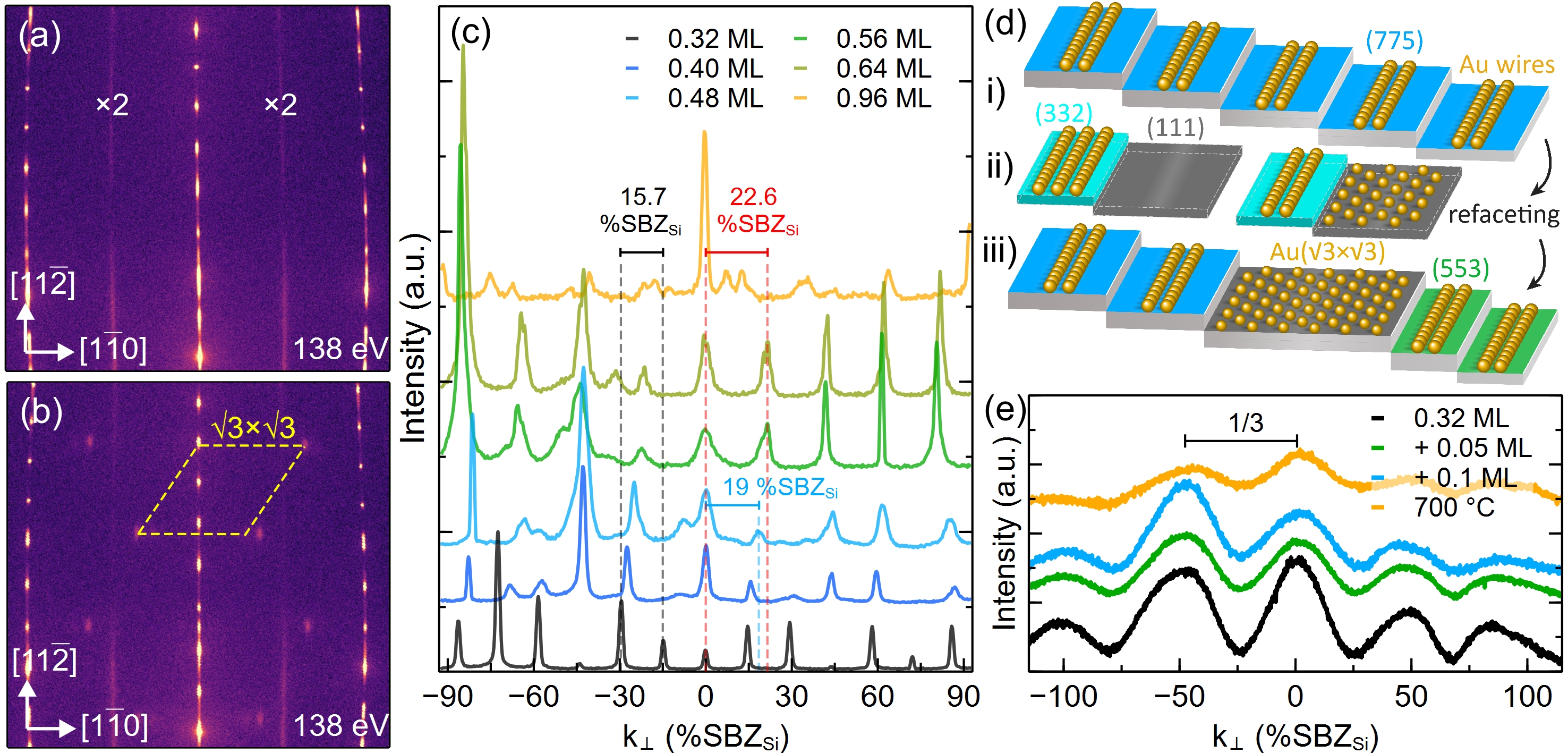}
\centering
\caption{\label{fig2} Exemplary SPA-LEED patterns for the Si(775)-Au surface at an Au concentration of 0.56 (a) and 0.64~ML (b). (c) High-resolution diffraction profiles for various Au concentrations on the Si(775) surface along the step train (i.e., in the [11$\overline{2}$] direction along the vertical center sequence of spots). Dashed lines mark the spot positions of three prominent facets: the original (775) facet (15.7\% of SBZ) and the emerging (332) (19.0\%) and (553) facets (22.6\%). (d) Sketch (not to scale) of the original Si(775) surface (I) and upon refaceting to (332) (II) and finally (553) (III). Stage (II) defines two possible scenarios discussed in the text. (e) Intensity modulation of the $\times 2$ streaks perpendicular to the steps, showing 1/3 periodicity, as a function of surplus Au deposition and annealing. The data were recorded at a primary electron energy of 138 eV.} 
\end{figure*}
On both surfaces, dimerization of the Au chains is indicated by streaks with $\times$2 periodicity along the steps, i.e., in the $[1\overline{1}0]$ direction (Fig.~\ref{775Tdep}). Along the wires,  correlation lengths between 150 nm and 180 nm were deduced.\cite{Crain2006a,Mamiyev2019} 
Straight streaks in the diffraction pattern indicate missing correlation of $\times 2$ order between terraces. 
Interestingly, these streaks exhibit a $\times$3 modulation on Si(775)-Au that turns out to be robust against deviations from the optimal Au concentration up to 0.1~ML (Fig.~\ref{fig2}(e)). 
The existing structural model for Si(775)-Au with 0.32 ML coverage \cite{Braun2017} does not account for this modulation. 
\subsection{Au-induced refaceting}
\label{775refacet}
In this section we show that an increase of $\thetaup_{\mathrm{Au}}$ beyond the OCWs mentioned above has the opposite effect: Surplus Au destabilizes the initial facet orientation that is fixed by the macroscopic miscut. Even with this constraint, new facet orientations appear. In the following, we concentrate on the Si(775) surface, where we vary only $\thetaup_{\mathrm{Au}}$ while keeping all other preparation conditions fixed to illustrate this behavior. Increasing $\thetaup_{\mathrm{Au}}$ by up to 0.08~ML from the OCWs to a total of 0.40~ML, the ($1\times1$) step train spots are broadened and slightly shifted in the $[11\overline{2}]$ direction, indicating a reduction of step-step correlation and the beginning of formation of new facets that can only be identified at higher $\thetaup_{\mathrm{Au}}$ (Figs.~\ref{fig2}(a)--\ref{fig2}(c)). 
Thus, the tolerance towards Au surplus atoms is much higher than on Si(553), which allows only a surplus of 0.03~ML (see also Fig.~\ref{775Tdep}) \cite{Mamiyev2021a}.
The 1/3 modulation of the $\times$2 streaks turns out to be robust against surplus Au atoms (Fig.~\ref{fig2}(e); also see Fig.~\ref{othercoverages}). Only intensity is affected. Therefore, it can be taken as a further signature of the existence of Si(775)-Au facets. 

Already at $\thetaup_{\mathrm{Au}}$ = 0.48~ML, the original (775) spots cannot be detected anymore, indicating disappearance of correlated facets with this orientation. 
Similarly, the vanishing of the $1/3$ modulation of the $\times$2 streaks normal to the terraces at $\thetaup_{\mathrm{Au}}$ = 0.56~ML (see Fig.~\ref{fig2}(e)) points in the same direction. 
Interestingly, correlated facets with (553) orientation appear for $\thetaup_{\mathrm{Au}}$ between 0.56 and 0.64 ML. 
We discuss this concentration first before coming back to $\thetaup_{\mathrm{Au}}$ = 0.48~ML.
Exemplary SPA-LEED patterns for the 0.56~ML and 0.64~ML Au coverages are shown in Figs.~\ref{fig2}(a,b).
While at the former Au concentration this orientation seems to be the only detectable facet orientation, the simultaneous existence of ($\sqrt{3}\times\sqrt{3}$) spots (Fig.~\ref{fig2}(b)) indicates that there must be coexistence of (553) with (111)-oriented facets. Au forms a ($\sqrt{3}\times\sqrt{3}$) structure on Si(111) at monolayer coverage.\cite{Nagao1998} The (111) terraces show no splitting and thus are invisible in Fig.~\ref{fig2}(c). 
The existence of only these two facets at an average Au coverage of 0.64~ML with local saturation coverages of 0.48~ML for (553) and 1~ML on the (111) facet is supported by a simple geometric consideration under the constraint that the macroscopic orientation must be maintained. 
From geometry, the fractional area of (553) must then be 69.1~\%. 
Taking the different local saturation concentrations of Au just mentioned on these two facets, complete filling of these two facets is reached at an average $\thetaup_{\mathrm{Au}}$ of 0.64~ML, in good agreement with the experimental observation. 

With the known structures of Si(775)-Au \cite{Braun2017}, Si(553)-Au \cite{Krawiec2010,Aulbach2013} at optimal $\thetaup_{\mathrm{Au}}$, and qualitatively, the monolayer structure of Si(111)-Au($\sqrt{3}\times\sqrt{3}$) \cite{Nagao1998}, this result suggests an interesting mechanism for facet formation (see also Fig.~\ref{fig2}(d)):
The first two structures form one double-chain of Au per terrace. Above $\thetaup_{\mathrm{Au}}$ = 0.32~ML, small amounts of excess Au beyond that required for an ordered double chain can still be accommodated near the step edge with a net energy gain \cite{Fink2022}. Beyond a surplus concentration of 0.08~ML, however, it seems to be more favorable to accommodate this surplus of Au by just reducing the terrace size, while keeping the main structural motif of the double-strand of Au unchanged.
A third structural element is then needed for compensation of the increased surface inclination by this process, which exists in the form of (111)-terraces that are clearly identifiable at the higher Au concentrations just discussed. 

As mentioned, at 0.48~ML of Au the step-train spots no longer appear at the (775) position (15.7~\%SBZ) but at about 19~\%SBZ, shifted roughly halfway towards the (553) spots (Fig.~\ref{fig2}(c)). 
This position corresponds to a (332) facet (terrace width 17.9~\AA, inclination $10.0^\circ$ with respect to (111)). 
The fixed macroscopic miscut determines the area fractions, here about 85~\% (332) and 15~\% (111). 
These (111) miniterraces are expected to be small, randomly distributed,  and not necessarily covered with an ordered layer of Au. 
Therefore, they remain invisible in LEED.

If a double chain of Au also exists on each of these (332) facets, they account for 0.37~ML of Au; together with monolayer-covered (111) facets, an average concentration of 0.47~ML is reached, which is close to the nominal 0.48~ML. 
As another extreme, a triple chain of Au (6 atoms per cell, as in the metastable model of Ref.~\cite{Braun2017}) corresponds to 0.55~ML on (332) and would leave only about 0.1~ML on the (111) areas. 
Scenarios between these two cases are possible that satisfy the given Au budget but cannot be distinguished here by LEED.
The additional Si row compared with Si(553) changes band structure, band filling, etc., and hence alters the plasmon dispersion, as seen in the next section. 

Coming back to  $\thetaup_{\mathrm{Au}}$ = 0.56~ML, already at this concentration the $\sqrt3\times\sqrt3$ superstructure becomes faintly visible after extended annealing (not shown in Fig.~\ref{fig2}(a)) and gets more pronounced at higher Au coverages. 
Splitting of its spots in the [1$\overline{1}$0] direction (e.g., $\thetaup_{\mathrm{Au}}$ = 0.64~ML, Fig.~\ref{fig2}(b)) indicates that there is incommensurability in this structure, leading to an ordered network of stacking faults in this direction. 
The elongated spots in the $[11\overline{2}]$ direction, on the other hand, indicate that there is still a sufficient density of steps for relaxation and no correlation across the terraces. 
When $\thetaup_{\mathrm{Au}}$ approaches 1 ML, there is an increase in disorder, evident from the increase in background intensity, but also new small diffraction peaks appear that are compatible with the formation of (331) facets.
Previously, (331) facets were identified at different average inclination angles and higher annealing temperatures \cite{Hild2002}, but no detailed structural information exists for these facets, which are too narrow to accommodate a double strand.
\begin{figure*}
\centering
\includegraphics[width=0.9\textwidth]{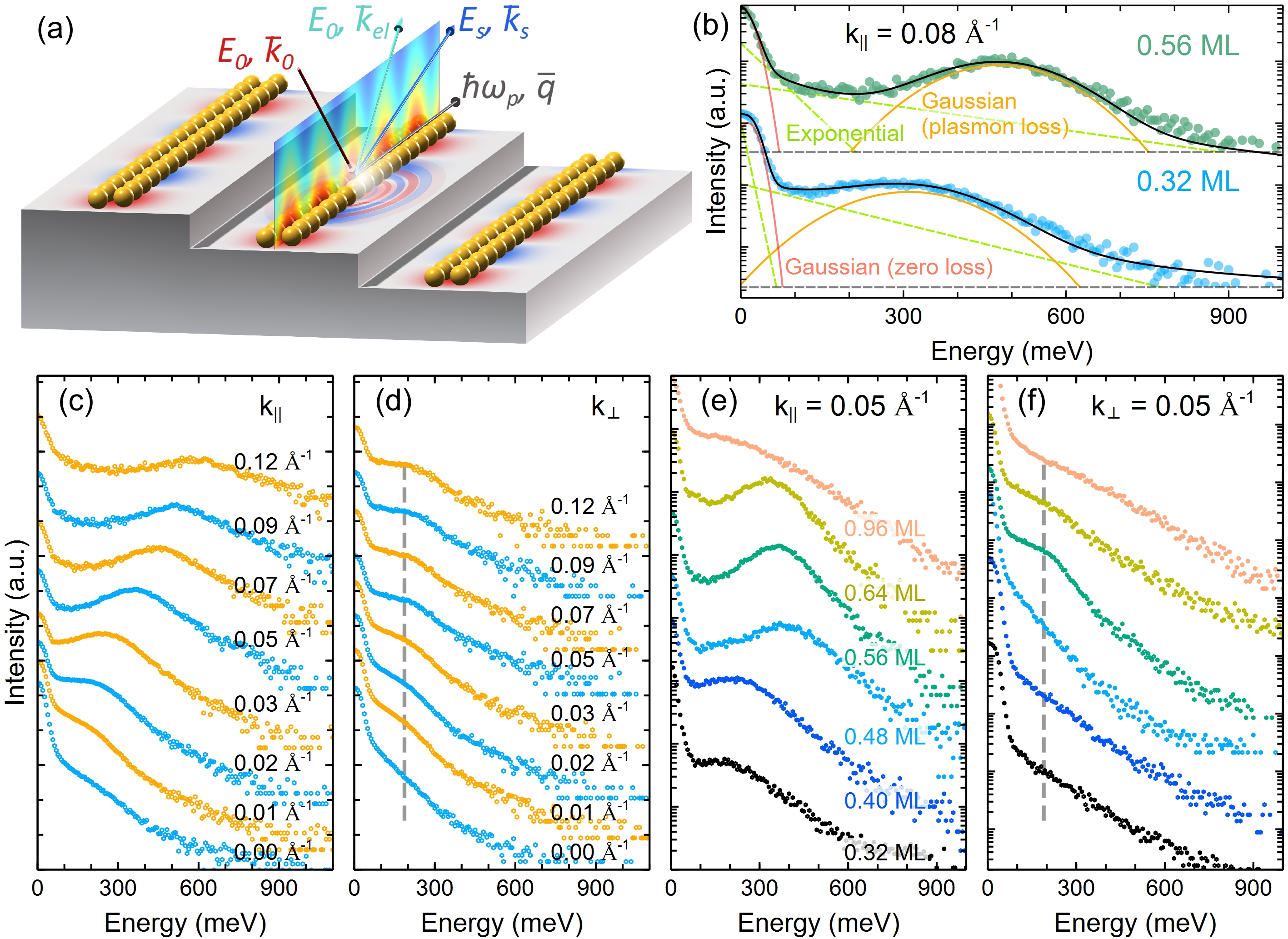}
\caption{(a) Schematic of plasmon excitation in the Au atomic chains by inelastic electron scattering (EELS). An incident electron with energy $E_0$ and wave vector $\overline{k}_0$ (red) is scattered inelastically into the state $E_s$, $\overline{k}_s$ (blue) by exciting a plasmon with energy $\hbar\omega_p$ and wave vector $\overline{q}$ (black). The elastically (specularly) scattered electron, with $E_0$ and $\overline{k}_{el}$, is shown in teal. Energy and in-plane momentum conservation give $\hbar\omega_p = E_0 - E_s$ and $\overline{k}_0 = \overline{k}_s + \overline{q}$, where $\overline{k}_0$, $\overline{k}_s$ and $\overline{q}$ denote the components parallel to the surface. The in-plane momentum transfer is decomposed as $\overline{q} = \overline{k}_\parallel + \overline{k}_\perp$, with $\overline{k}_\parallel$ and $\overline{k}_\perp$ along and perpendicular to the Au chains, respectively. The oscillating color pattern along the wires schematically indicates the plasmon charge-density oscillation.
(b) Loss spectra for the 0.32 and 0.56 ML coverages with an exemplary fitting routine.
(c,d) Momentum- and energy-resolved energy loss spectra recorded for 0.56~ML of Au deposited on the Si(775) surface with the momentum transfer parallel ($k_{\parallel}$) and perpendicular ($k_{\perp}$) to the Au chains, respectively.
(e,f) The loss spectra for all tested Au coverages at $k_{\parallel}$ = 0.05 \AA$^{-1}$ and $k_{\perp}$ = 0.05 \AA$^{-1}$, respectively. The dashed lines in (d,f) mark the nondispersive loss.
\label{spectra}}
\end{figure*}
Summarizing this section, the adsorption of submonolayers of Au strongly modifies the formation energies of facets and steps. 
This has the consequence that regularly ordered (775) facets that correspond in our case to the macroscopic inclination appear in the presence of Au coverage. 
Optimum order is obtained with $\thetaup_{\mathrm{Au}}$ = 0.32~ML. 
For higher $\thetaup_{\mathrm{Au}}$, the (775) orientation is destabilized, and (332)-oriented facets are favored above 0.40 ML, which coexist with (111) facets. These turn into a coexistence of (553) and (111) facets above an average Au concentration of 0.50 ML. 
In other words, the local formation of a higher step concentration for the (553) facets is overcompensated by keeping the double-strand of Au and (111) facets with $\sqrt{3}\times \sqrt{3}$ islands with local monolayer Au concentration.
Saturation of this coexistence structure is reached at $\thetaup_{\mathrm{Au}}$ = 0.64~ML.
Higher Au concentrations favor monolayer-covered (111) facets coexisting with (331) facets. 
Under our conditions of investigation, these are not well ordered, but order may be achieved at higher annealing temperatures \cite{Hild2002}. 
\subsection{Plasmonic excitations on the refaceted Si(775)-Au surface}
As a further step, we investigate the electronic consequences of these Au-induced structural modifications close to the Fermi level using systematic plasmon spectroscopy via energy- and momentum-resolved electron energy loss spectroscopy (Figs.~\ref{spectra}(a,b)). 
Thus, we are able to identify individual gold-covered facets via their characteristic plasmon dispersion. 
As we will show, not all facets are conducting. 
Insulating facets lack low-energy quasi-1D plasmons, so they are invisible in this type of spectroscopy. 

Figures~\ref{spectra}(c,d) present momentum- and energy-resolved loss spectra taken from the Si(775)-Au surface at $\thetaup_{\mathrm{Au}}$ = 0.56 ML.
 The characteristic exponential Drude background confirms a metallic state, while the dispersive losses correspond to plasmonic excitations within the partially filled bands of the atomic \(\text{Au}\) chains.\cite{Sanna2018,Nagao2006} 
 These collective excitations exhibit exceptionally narrow half-widths compared to typical two-dimensional (2D) metallic sheet plasmons, indicating high structural coherence and reduced intrinsic damping within the wire arrays.\cite{Mamiyev2024,Yu2008,Politano2015} 
 
 \par Across all evaluated $\thetaup_{\mathrm{Au}}$, the collective response remains strictly anisotropic; dispersive plasmon modes are visible exclusively in the direction along the wires (Figs.~\ref{spectra}(c)--\ref{spectra}(f)). 
In contrast, in the perpendicular direction only weak, non-dispersive losses at $\sim$240 meV can be observed (Figs.~\ref{spectra}(d,f)). These features are assigned to metallic quantum well states (QWS) confined to single terraces. The QWS intensity is only visible in the Au coverage range between 0.40 and 0.64 ML, with a maximum at 0.56~ML. Therefore, it seems to be associated with the formation of (332) and (553) facets. The latter disappears for $\thetaup_{\mathrm{Au}}$ $\textgreater$ 0.64 ML. The onset of an increasing amount of disorder before this concentration is reached (see indications below) may smear out this confinement potential so that the intensity of the QWS already decreases before the maximum concentration of (553) facets is reached. 

\begin{figure}[t]
\centering
\includegraphics[width=0.48\textwidth]{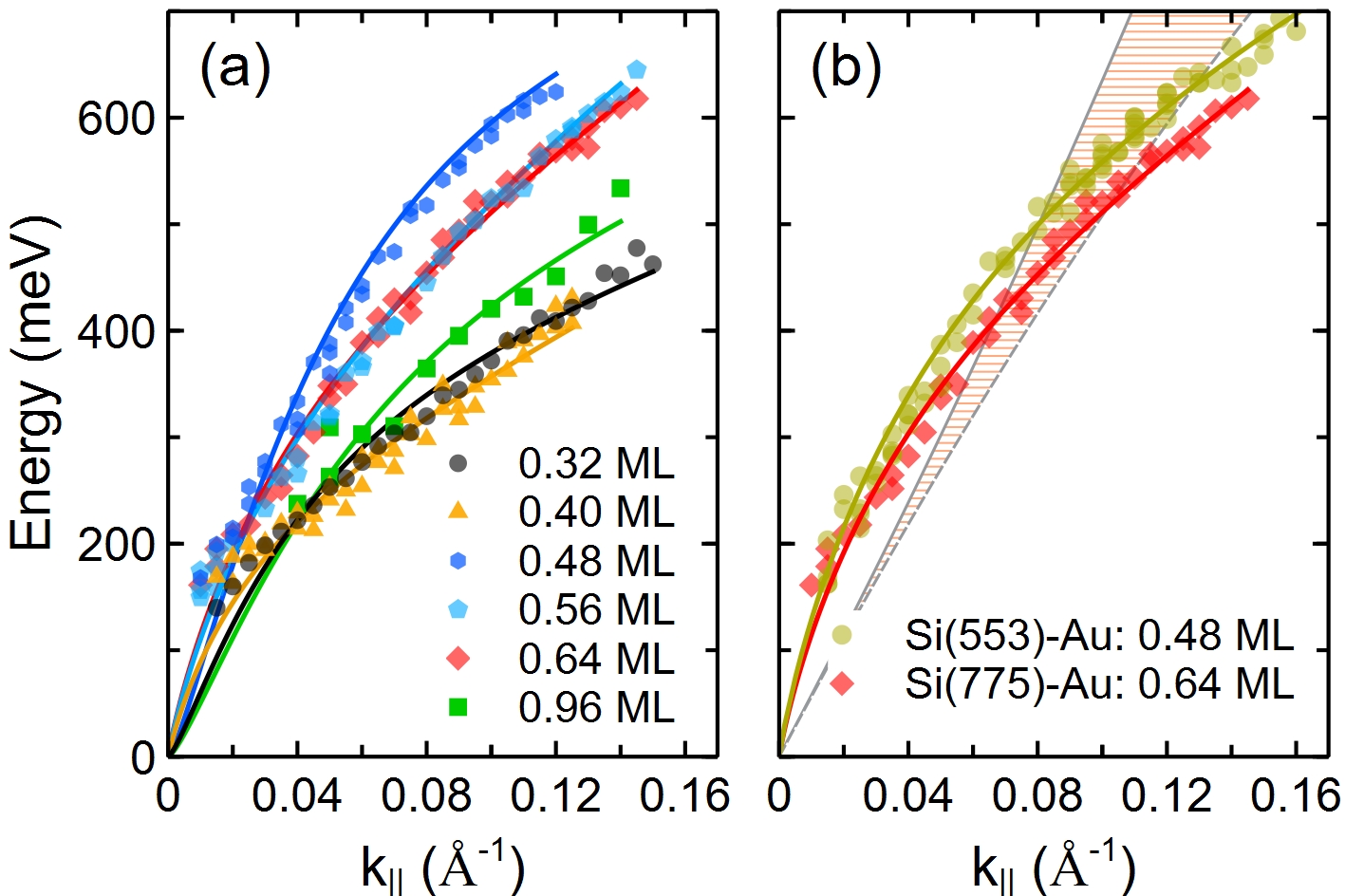}
\caption{(a) Plasmon dispersions for Si(775)-Au at various gold coverages. The fit lines are determined according to Ref. \cite{Lichtenstein2016}. (b) Comparison of the plasmon dispersion of Si(775) and Si(553) at $\thetaup_{\mathrm{Au}}$ = 0.64~ML for Si(775) and 0.48~ML for Si(553). The hatched area shows the electron-hole ($e$-$h$) continuum according to Ref. \cite{Lichtenstein2018}. 
\label{disp}}
\end{figure}

To extract the plasmon dispersion, the loss spectra were fitted using Gaussian functions, an exponentially decaying Drude background, and a linear background (see Fig.~\ref{spectra}(b)). 
The resulting plasmon dispersions for all $\thetaup_{\mathrm{Au}}$ are shown in Figs.~\ref{disp}(a,b). Dispersing plasmon losses along the wire direction can be identified for $k_\parallel > 0.01$\AA$^{-1}$\ and for all $\thetaup_{\mathrm{Au}}$ investigated. 
They are compatible with the expected quasi-1D dispersion.\cite{Moudgil2010}
Observation is limited by instrumental k-resolution, but also by finite concentrations of stacking faults along the wires. 

Although both the Si(775) and the Si(553) surfaces at optimal $\thetaup_{\mathrm{Au}}$ contain the same structural motif of a double strand of Au, the slopes of their plasmon dispersion differ by about 50\%. 
While intuitively the smaller terrace width and the higher confinement on the Si(553) compared to the Si(775) surface seem to yield a reasonable explanation for this observation, the close coupling of plasmon dispersion with the unoccupied band structure of those bands crossing the Fermi level \cite{Sanna2018} favors a different interpretation: In contrast to Si(553)-Au, three bands of the unoccupied band structure associated with Si adatoms, restatoms and Au chains are involved for Si(775)-Au \cite{Braun2017,Fink2022} that are not resolved in plasmon spectroscopy, but lead to a larger spatial distribution of unoccupied bands close to the Fermi level ($E_F$). 
This fact rationalizes the flatter plasmon dispersion on Si(775)-Au, but also the much higher robustness of the plasmon dispersion (and facet stability) of this facet towards deviations from the OCWs (see Fig.~\ref{disp}(a) and \cite{Mamiyev2021a}).

Using the measured dispersions as fingerprints for specific facet orientations, the virtually identical dispersion at $\thetaup_{\mathrm{Au}}$ = 0.40 ML compared with $\thetaup_{\mathrm{Au}}$ = 0.32~ML indicates that the (775) terraces are still dominant at this $\thetaup_{\mathrm{Au}}$.  
This situation changes drastically when $\thetaup_{\mathrm{Au}}$ is increased to 0.48~ML, yielding a dispersion curve with the steepest slope of all Au concentrations tested. 
It is even higher than that on macroscopic Si(553) at the same Au coverage.
According to our identification with LEED above, it belongs to the (332) facets (The (111) facets, see below, do not contribute to the plasmon signal). 
 
The plasmon dispersion for higher $\thetaup_{\mathrm{Au}}$, tested at 0.56 and at 0.64~ML, can be identified with the Au-covered (553) facets, although the dispersion is slightly below that of macroscopic Si(553)-Au in the high-coverage wires (HCWs) phase (see Fig.~\ref{disp}(b)).  
This phase turned out to be highly sensitive to structural modifications, especially to Au surplus atoms \cite{Mamiyev2021a}.
This high sensitivity is most likely the reason for the lower slope of  dispersion at the $\thetaup_{\mathrm{Au}}$ of 0.56 and 0.64 ML, i.e.,
a finite concentration of Au surplus atoms seems to be present at these Au concentrations on the (553) facets.

No indications for other dispersing contributions in the electron energy-loss spectra, especially one corresponding to the (111) facets with monolayer Au coverage,  could be identified. 
There are only two possibilities to explain this finding: (i) Facets coexisting with those of (553) orientation are small and strongly disordered so that their intensity is distributed over a wide angular range. 
(ii) The newly formed facet(s) are insulating, i.e., a low-energy plasmon does not exist on these facets.
Suggestion (ii) seems to be more likely for the following reason: Virtually the same plasmon dispersion curves were measured for $\thetaup_{\mathrm{Au}}$ of 0.56~ML and 0.64~ML. 
For these Au concentrations, the coexistence with (111) facets covered with 1~ML of Au was shown above. 
The latter facets are obviously invisible to plasmon spectroscopy. 
Therefore, we conclude that the $(\sqrt{3}\times\sqrt{3})$R30$^\circ$ phase at monolayer Au coverage is insulating or has very low conductance. 

When the Au coverage is increased beyond 0.64~ML, a dispersing loss feature along the step direction can still be identified, though strongly attenuated. 
Here, we suggest that this intensity may arise from small (331)-oriented facets that have not been characterized otherwise so far.\cite{Pedri2007} 
Finally, in order to stimulate further theoretical considerations of the plasmon excitation process, we want to show a few details of quasi-1D plasmon excitation and line widths as a function of $k_\parallel$  as well as of plasmon excitation energy (equal to the energy loss in EELS). 

\begin{figure}[ht]
\centering
\includegraphics[width=0.48\textwidth]{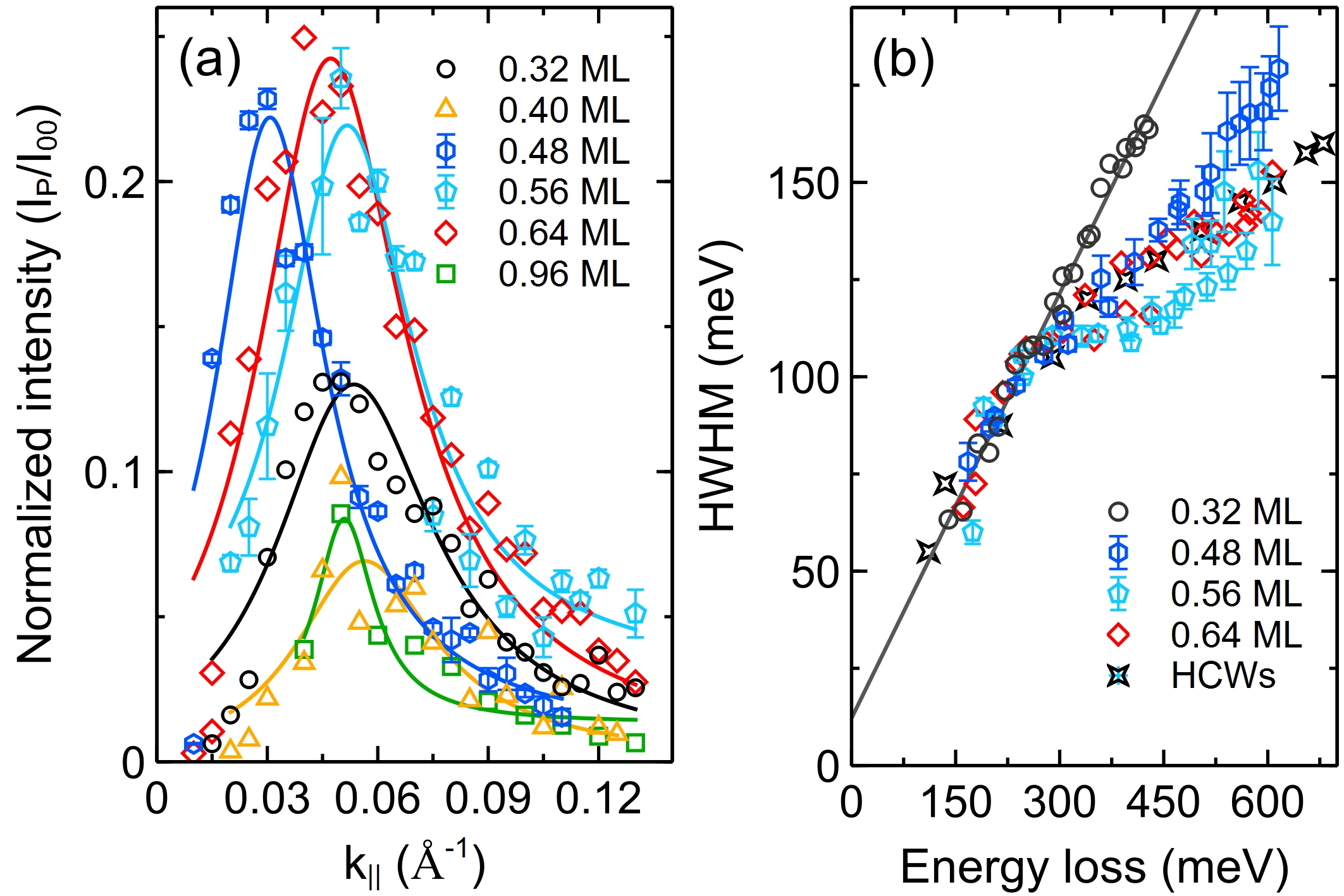}
\caption{(a) Intensities of the plasmon loss on Si(775) at different $\thetaup_{\mathrm{Au}}$, normalized to the elastic peak intensities at the same value of $k_\parallel$. 
The curves are asymmetric Lorentzian fits according to Eq.~(\ref{eq2}). (b) HWHMs of the plasmon loss versus plasmon energy. 
Data for the 0.40 and 0.96~ML Au coverages with low signal-to-noise ratios are shown in Fig. \ref{widthSI} in the Supplemental Material. The line is meant only as a guide to the eye. Data from the HCWs of Si(553)-Au (black stars) \text{\cite{Mamiyev2020thesis}} are given for comparison.} 
\label{widthnew}
\end{figure}

For this purpose, the momentum-dependent plasmon intensity $I(k_{\parallel})$, normalized with respect to the elastic peak intensities, was fitted using an asymmetric Lorentzian profile:
\begin{equation}\label{eq2}
I(k_{\parallel}) = I_0 + I_{\text{max}} \cdot \frac{1 + \xi(k_{\parallel} - k_{\max})}{\left[ \frac{k_{\parallel} - k_{\max}}{\gamma / 2} \right]^2 + 1}
\end{equation}
where $I_{0}$ is the baseline background offset, $I_{\text{max}}$ is the peak intensity, $k_{\text{max}}$ is its momentum position, $\gamma$ is the full width at half maximum of the underlying symmetric Lorentzian component, and $\xi$ parameterizes the line-shape asymmetry arising from collective-mode coupling to the single-particle continuum. The highest excitation probability, $I_{\text{max}}$, measured as the loss intensity normalized to the elastic peak at a preset $k_\parallel$, is always found close to $k_\parallel = 0.05$~\AA$^{-1}$, irrespective of the quality of long-range order in the layers. 
Therefore, it seems that the form of the curve in Fig.~\ref{widthnew}(a) is governed by the plasmon excitation process by inelastic electron scattering.  
However, also the band structure may play a role, as indicated by the shift of $k_{max}$ to its minimum value of $k_\parallel= 0.031\text{ \AA}^{-1}$ and the small width of the resonant peak when (332) facets are formed at $\thetaup_{\mathrm{Au}}$ = 0.48~ML. Unfortunately, the band structure of the Au-covered (332) facet is unknown at present. 

\par Turning to the half-widths at half maximum (HWHM)  of the plasmon-loss peaks as a function of plasmon excitation energy, the most striking property is that the extrapolation to zero excitation energy is compatible within error bars with HWHM = 0 meV for all $\thetaup_{\mathrm{Au}}$. 
This behavior is expected if the decay into $e$-$h$ pairs represents the dominant decay channel for plasmons: 
Since momentum conservation is still valid, a plasmon at a given $k_\parallel$ can only decay into an $e$-$h$ pair with the same $\Delta k_\parallel$. 
Furthermore, for low-dimensional plasmons $\rm{E_{plasmon}} \rightarrow 0$ when $\rm{k_\parallel} \rightarrow 0$, which requires also $\rm{HWHM} \rightarrow 0$.   
Therefore, turning this argument around, it seems that the plasmon excitation process by inelastic electron scattering yields a negligible contribution to the HWHM. 

At plasmon energies above 230 meV, the curves split with a continuation of the linear dependency for $\thetaup_{\mathrm{Au}}$ = 0.32~ML  (similarly for $\thetaup_{\mathrm{Au}}$ = 0.40 and 0.96~ML, see Fig.~\ref{widthSI}). 
All other curves show a sub-linear increase above this excitation energy. 

Assuming again that $e$-$h$ pair generation is the main decay mechanism for plasmons, we exploit now the close relation between band structure and plasmon dispersion close to $E_F$, in order to give a tentative explanation for the observed behavior of HWHM as a function of plasmon energy  \cite{Moudgil2010, Sanna2018}. 
For a strictly linear dispersion of a 1D band crossing $E_F$, the available phase space for $e$-$h$ pair generation by plasmon decay will also increase linearly due to the necessary momentum conservation just described. 
However, curvatures, if positive in the occupied and/or negative in the unoccupied parts, reduce the available phase space compared to linear dispersion.
This is the case for the (553) facets covered with half a monolayer of Au, whose band structure and its relation to plasmon dispersion were investigated in detail theoretically \cite{Sanna2018}.
The situation is particularly simple here, since a single band crosses the Fermi level. 
Thus, the shape of HWHM as a function of plasmon energy can be understood, at least qualitatively, for the Au coverages 0.56 and 0.64 ML. 
In fact, the results for HWHM at 0.56~ML of Au on Si(775) and those at 0.48~ML for Si(553), which yield the same ordered Au structure, as demonstrated above, are almost identical.   
Although there must be structural differences for  0.48~ML of Au on (775), as described above, the behavior is very similar to those just mentioned, but with a higher slope at high plasmon energies. The situation is more complicated for the optimal coverage of 0.32~ML of Au on Si(775). Here, at least two bands with similar slope \cite{Braun2017} cross $E_F$. Also, disorder on these wide terraces may play a role, which smears out the band structure. Both effects will lead to more linear curves in Fig.~\ref{widthnew}(b). This is particularly obvious from the linear curves obtained for the only short-range ordered layers at 0.40~ML and at 0.96~ML (see Fig.~\ref{widthSI}(b)). 
\vspace*{4ex}
\section{Summary and conclusions}
Varying the Au concentration on the stepped Si(775) surface, we demonstrated that the preferred facet orientations are strongly dependent on this concentration. 
Since the average step density, and thus the total number of steps, is fixed by the macroscopic surface orientation, it is only the variation of facet (free) energy as a function of Au concentration that, together with the favored ordered structures on these facets, determines the coexistence of the various facets formed. 

\par Whereas the 0.32~ML Au coverage clearly stabilizes the Si(775) facet, coexistence with an increasingly large fraction of (111)-oriented facets (hosting a monolayer of Au with $(\sqrt{3}\times \sqrt{3})\rm{R}30^\circ$ order) was found above an Au concentration of 0.40~ML. 
The macroscopic orientation is maintained by steeper and steeper facets starting from (775) to (332), (553) and finally (331) orientations.
With the fixed tilt along the $[11\overline{2}]$ and the fixed average step density, it is obvious that the surface free energy increases from the (111) orientation along the sequence just given. 
The increasing admixture of (111)-oriented facets drives the system away from quasi-1D towards 2D properties. 

\par Plasmon spectroscopy yields information about this facet sequence electronically. 
The response remains strictly one-dimensional along the wires, with the dispersions taken at this point as fingerprints for the (775), (332), (553) and (331) facets. 
According to this spectroscopy, the (111) facet covered with 1~ML of Au seems to be insulating. 
Due to the restricted phase space in these quasi-1D systems, the main mechanism for plasmon decay is fully compatible with the generation of $e$-$h$ pairs. 

\par Our results also show that adsorbate-driven faceting modifies not only the atomic structure but also the collective electronic response of atomic wires, demonstrating that Au coverage can be used to tune the plasmon dispersion over a wide range. Establishing the atomic structure of the (332) facet, particularly whether its enhanced dispersion originates from a third Au row or a different band filling, requires atomically resolved microscopy and band-structure calculations for the refaceted surfaces.

\vspace*{4ex}
\section*{ACKNOWLEDGMENTS}
We gratefully acknowledge financial support from the Deutsche Forschungsgemeinschaft in the research unit FOR 1700, and Niedersächsisches Ministerium für Wissenschaft und Kultur through the graduate school ‘contacts in nanosystems’.

\section*{DATA AVAILABILITY}
The authors confirm that the primary data supporting the conclusions of this work are included in the paper. Additional data that are not publicly available are available from the corresponding author upon reasonable request.

\bibliography{plasmon_library_10.12.2026}

\clearpage
\onecolumngrid

\begin{appendices}

\setcounter{equation}{0}
\setcounter{figure}{0}
\setcounter{table}{0}
\setcounter{section}{0}

\renewcommand{\theequation}{S\arabic{equation}}
\renewcommand{\thefigure}{S\arabic{figure}}
\renewcommand{\thetable}{S\arabic{table}}
\renewcommand{\thesection}{SI.\arabic{section}}

\clearpage
\onecolumngrid

\begin{center}
\textbf{\LARGE Supplementary Information}\\[0.5cm]
\textbf{\large Quasi-one-dimensional adsorbate-induced refaceting and plasmon evolution mediated by gold atomic wires on Si(775)}

\vspace{0.4cm}
Zamin Mamiyev$^{1*}$ and Herbert Pfn\"ur$^{2}$\\[0.2cm]
\small{\textit{$^1$Institut f\"ur Physik, Technische Universit\"at Chemnitz, Reichenhainer Str. 70, D-09126 Chemnitz, Germany}}\\
\small{\textit{$^2$Institut f\"ur Festk\"orperphysik, Leibniz Universit\"at Hannover, Appelstr. 2, D-30167 Hannover, Germany}}\\
\end{center}
\vspace{0.5cm}
\begin{figure}[ht]
\centering
\includegraphics[width=0.48\textwidth]{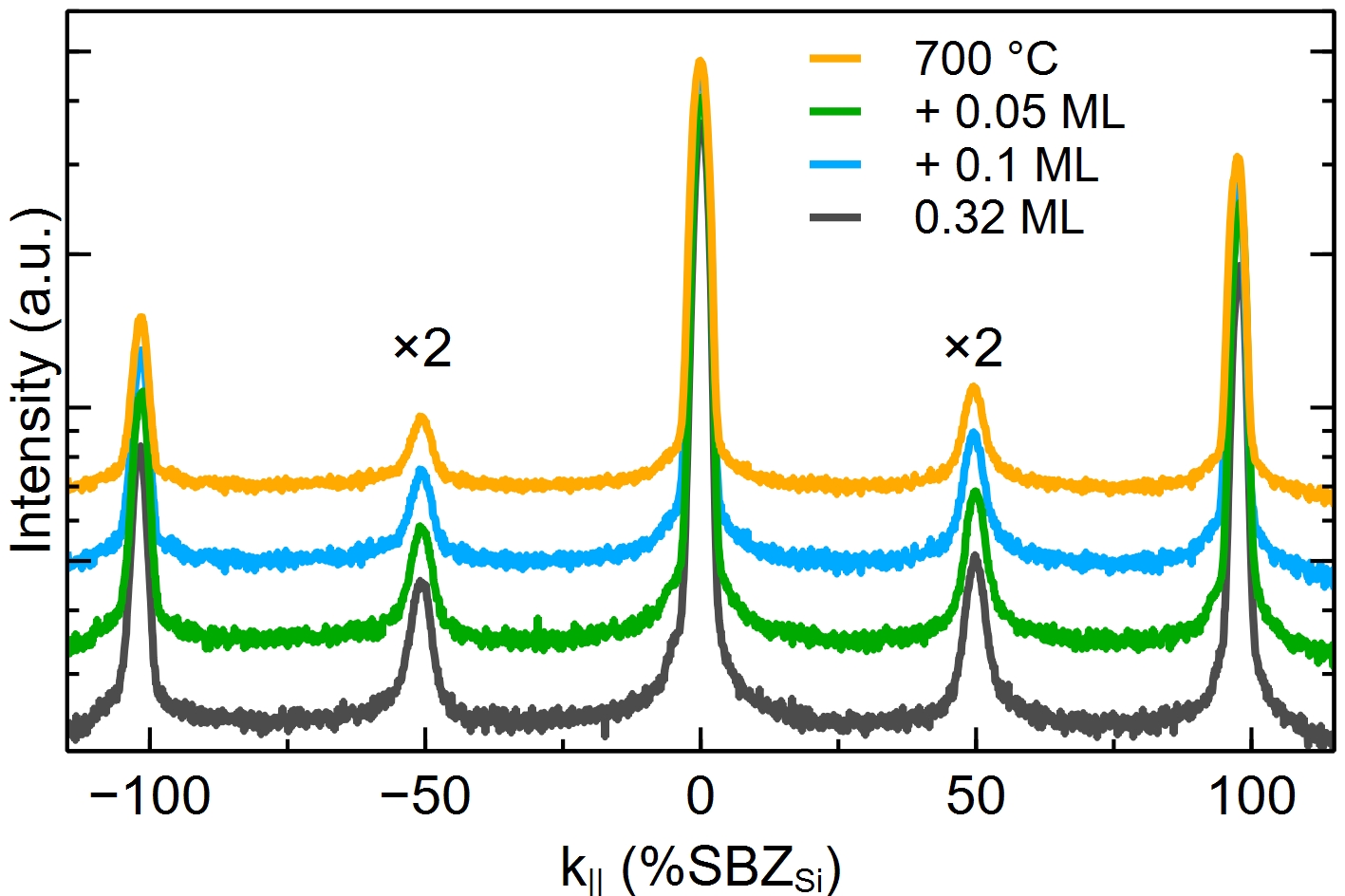}
\caption{Si(775)-Au: Robustness of the double strand of Au atomic wires against surplus Au adsorption and annealing, in sequence.  
Diffraction profiles along the wires for the optimal coverage (0.32 ML) and after additional Au deposition and further annealing. 
SPA-LEED line scans were taken along the $[1\overline{1}0]$ direction through the (00) spot.   
Curves are vertically offset for clarity. 
The sharp peaks at 0 and $\pm$100 \%SBZ are integer-order spots of the $1\times1$ lattice along the wires. 
The peaks at $\pm$50 \%SBZ are the $\times2$ spots caused by dimerization of the Au chains. 
Their positions do not shift with Au surplus or annealing, so the $\times2$ periodicity along the wires is retained; only the intensities change. 
Primary electron energy: 138 eV, as in Fig. 2.
\label{775Tdep}}
\end{figure}
\begin{figure}[ht]
\centering
\includegraphics[width=0.75\textwidth]{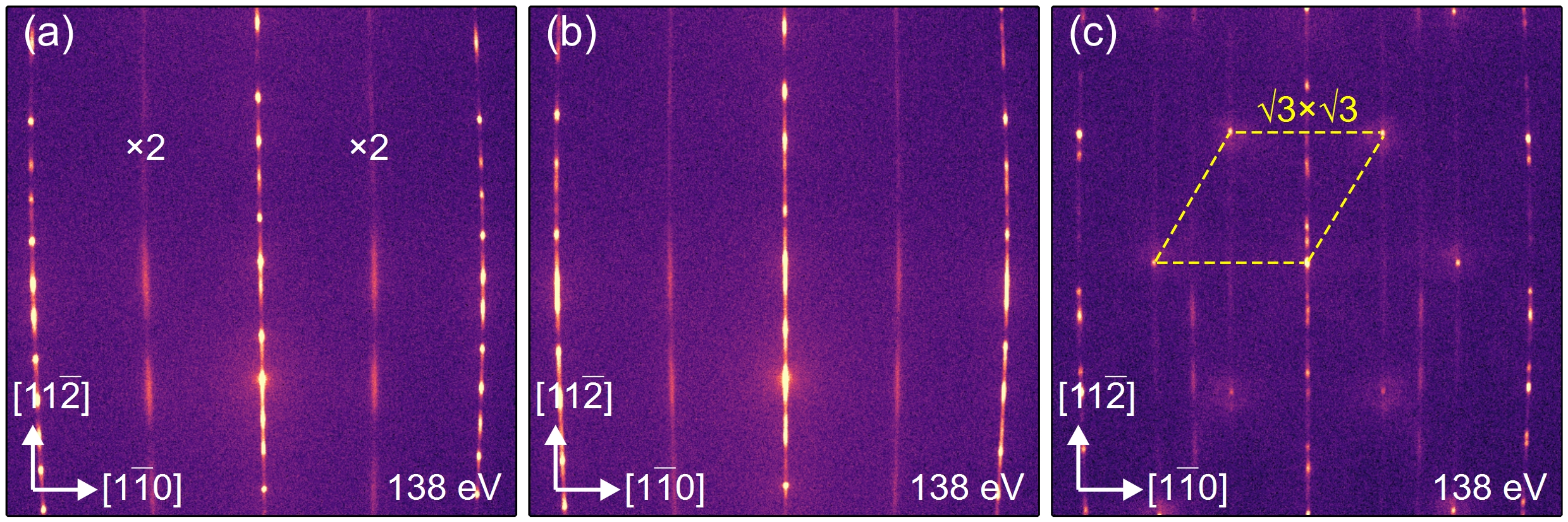}
\caption{SPA-LEED patterns of Si(775)-Au at the Au coverages  (a) 0.40 ML, (b) 0.48 ML, and (c) 0.96 ML. 
They complement Figs. 2(a,b) (0.56 and 0.64 ML). 
All images were recorded at a primary energy of 138 eV. 
(a) At 0.40 ML, the rows of step-train spots are broadened and slightly shifted along the $[11\overline{2}]$ direction, indicating reduced step-step correlation, while the $\times2$ streaks of the dimerized chains persist. (b) At 0.48 ML, the step-train periodicity is no longer that of the (775) orientation, but corresponds to (332) facets with a spot separation of 19 \%SBZ (see Fig.~2(c)). (c) At 0.96 ML, the $(\sqrt{3}\times\sqrt{3})R30^\circ$ unit cell of the monolayer-covered (111) areas (dashed rhomboid) is visible, together with an increased diffuse background. A weak $\times$3 modulation is also visible at 0.96 ML.
\label{othercoverages}}
\end{figure}
\begin{figure}[ht]
\centering
\includegraphics[width=0.48\textwidth]{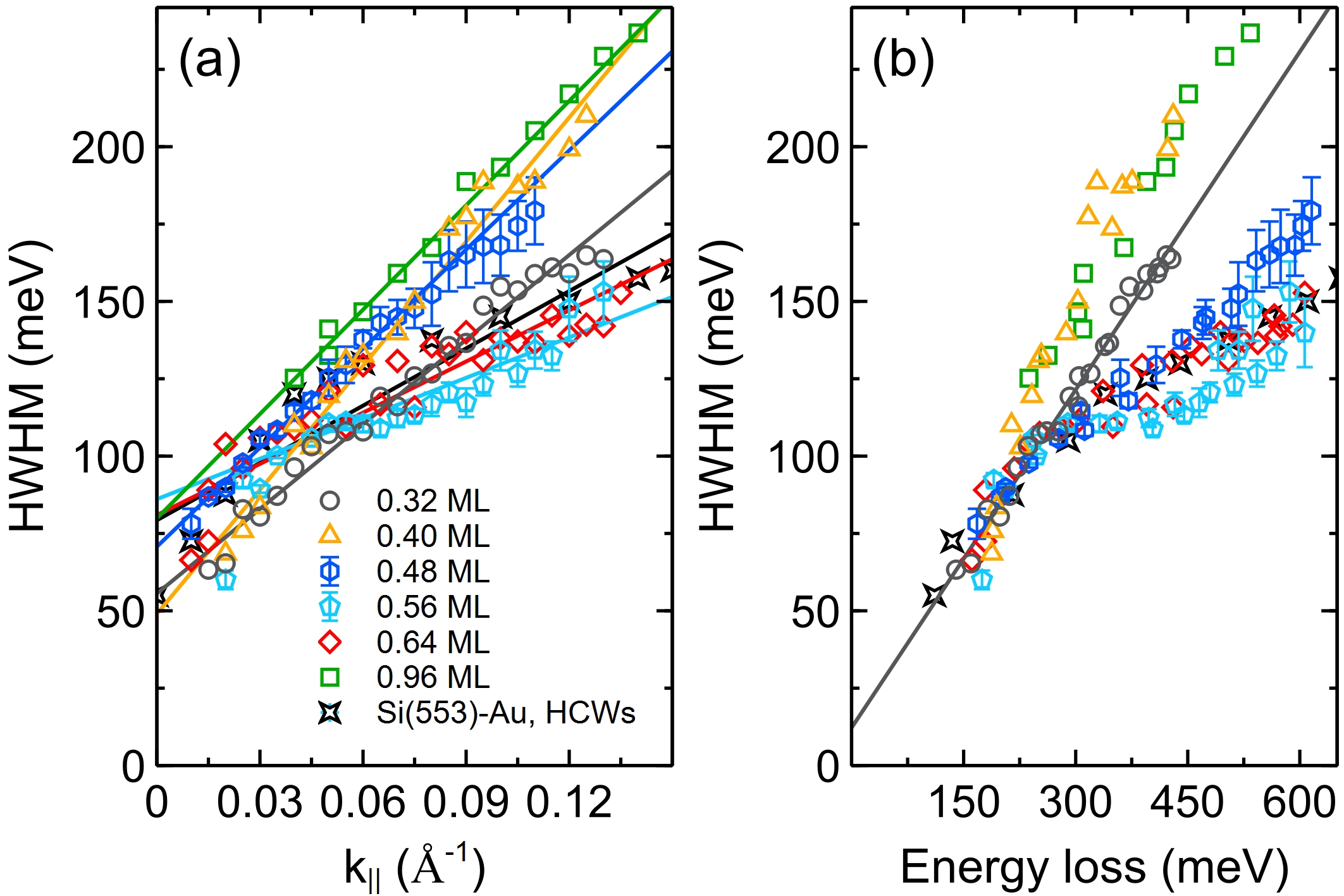}\\
\caption{Comparison of half-widths at half maximum (HWHM) of the dispersing plasmon loss on Si(775)-Au (a) as a function of parallel momentum transfer $k_\parallel$ and (b) as a function of plasmon energy (equal to the electron energy loss). 
Data are shown for Au coverages of 0.32 (black circles), 0.40 (orange triangles), 0.48 (blue hexagons), 0.56 (light-blue pentagons), 0.64 (red diamonds), and 0.96 ML (green squares). 
While no clear systematic trend can be derived from (a), the data below 230 meV loss energy fall on a common line. For interpretation and discussion, see main text. 
The data were measured at a primary energy of 20 eV. Black stars show the Si(553)-Au HCWs phase for comparison \cite{Mamiyev2020thesis}. 
Error bars are included where available. 
Lines are linear fits and are meant only as guides to the eye. 
\label{widthSI}}
\end{figure}

\end{appendices}
\end{document}